\documentclass[english, 10pt, letterpaper]{article} 
\usepackage{tcolorbox} 
\usepackage{xcolor} 
\definecolor{myred}{RGB}{153, 0, 0} 
\definecolor{mygreen}{RGB}{0, 70, 0} 
\definecolor{myblue}{RGB}{0, 102, 204} 
\usepackage{cite} 
\usepackage[T1]{fontenc} 
\usepackage[left = 0.59in, right = 0.59in, top = 0.89in, bottom = 0.72in]{geometry} 
\usepackage{wrapfig} 
\usepackage{graphicx} 
\usepackage{authblk} 
\usepackage[hidelinks]{hyperref} 
\usepackage{orcidlink} 
\usepackage{balance} 
\usepackage[misc]{ifsym} 
\usepackage{amssymb} 
\usepackage{amsmath} 
\usepackage{gensymb} 
\usepackage{babel} 
\usepackage{indentfirst} 
\usepackage{setspace} 
\usepackage{lettrine} 
\usepackage{fancyhdr} 
\usepackage{stackengine} 
\usepackage{caption} 
\providecommand{\indexterms}[1]{\small{\textbf{\textit{Index Terms---}}}#1} 
\providecommand{\abst}[1]{\textbf{\textit{Abstract---}}#1} 
\usepackage[scaled = 1]{helvet} 
\renewcommand\cite[1]{{\color{mygreen}[\citenum{#1}]}} 
\usepackage{microtype} 
\title{\Huge\textbf{Coupled Ring Oscillator for Analog Computing in the Frequency Domain}}
\author{\textbf{Taeju~Lee}{\,}\orcidlink{0000-0001-6304-3073}}

\affil{\small{Department of Electrical Engineering, Columbia University, New York, NY 10027, USA}\vspace{-9pt}}
\affil{\small{Engineering Division, Lawrence Berkeley National Laboratory, Berkeley, CA 94720, USA}}
\affil{{\Letter}{\,}e-mail: taeju.leo.lee@gmail.com}
\date{} 

\begin{document}
\onecolumn 
\maketitle
\pagestyle{fancy}
\fancyhf{}
\lhead{\footnotesize{LEE: COUPLED RING OSCILLATOR FOR ANALOG COMPUTING IN THE FREQUENCY DOMAIN}}
\cfoot{\thepage} 

\begin{center}
\begin{tcolorbox}[colframe = black!0!white, colback = black!0!white, coltext = black, height = 10.5cm, width = 14cm, after = \vspace{0pt}]
\noindent\small{\abst{\textbf{This work introduces an oscillation model for analog computing in the frequency domain using a coupled ring oscillator. The oscillation model consists of multiple sub-ring oscillators connected by sharing a single node. If the sub-ring oscillators are not coupled to each other and exist independently, each one oscillates at a frequency determined by a resistor weight. Then, when all the sub-ring oscillators are coupled by sharing a single node, the individual frequencies of all sub-ring oscillators are synchronized to a representative frequency. In this coupling mode, the representative frequency is determined by the averaged power of all sub-ring oscillators. Each sub-ring oscillator contributes to shifting the representative frequency by controlling a resistor weight. In summary, each sub-ring oscillator operates as a bitwise binary weighting, and the representative frequency is determined by the binary code represented by multiple sub-ring oscillators, enabling analog computing in the frequency domain. Compared to conventional oscillators such as voltage-, current-, and digitally-controlled oscillators that show a wide range of frequency tuning, the coupled ring oscillator can adjust a frequency within a narrow range depending on a binary-weighted code since the frequency is updated based on the averaged power of all sub-ring oscillators.}}}

\singlespacing\noindent\small{\indexterms{\textbf{Analog computing, coupled oscillators, frequency adder, frequency domain computing, frequency tuning, frequency hopping, frequency modulation, ring oscillator, synchronization.}}}

\singlespacing\singlespacing\noindent\footnotesize{Taeju Lee was with the Department of Electrical Engineering, Columbia University, New York, NY 10027 USA. He is now with the Engineering Division, Lawrence Berkeley National Laboratory (LBNL, Berkeley Lab), Berkeley, CA 94720 USA.}
\end{tcolorbox}
\vfill{ 
\begin{center}
\begin{tcolorbox}[colframe = black!0!white, colback = black!0!white, coltext = black, height = 1cm, width = 18cm]
\noindent\rule{\textwidth}{1pt} 
\raggedleft\footnotesize{\textit{Technical Reports}{\,}\copyright{\,}2026 Taeju Lee. All Rights Reserved.} 
\end{tcolorbox}
\end{center}
} 
\end{center}
	
\rfoot{\footnotesize{\textit{Technical Reports}}} 
\newpage
\tableofcontents

\newpage
\twocolumn
\section{\color{myblue}\Large{I}\large{NTRODUCTION}}
\lettrine[findent = 2pt, nindent = 0pt]{\textbf{S}}{\textbf{caling}} of complementary metal-oxide-semiconductor (CMOS) technology has made significant achievements in a variety of fields, including communications, computing, and sensor interfaces. According to applications, CMOS application-specific integrated circuits (ASICs) have been designed in numerous architectures by properly combining circuit blocks such as low-noise amplifiers (LNAs), analog-to-digital converters (ADCs), wireless transceivers, oscillators, etc. As CMOS technology has scaled down, the performance of each circuit block has significantly advanced, which in turn leads to significant advances in ASIC performance. Also, to further improve the circuit performance, each circuit block can be employed for different purposes other than its original role.

In an ASIC, an on-chip oscillator is one of the essential circuit blocks to orchestrate the massive number of logic gates. An oscillator can be designed in topologies, such as relaxation oscillators \cite{Choe2009relaxation}\text{\color{mygreen}--}\cite{Lu2019relaxation}, cross-coupled LC oscillators \cite{Svelto2000crosscoupled}\text{\color{mygreen}--}\cite{Shahmohammadi2016crosscoupled}, and ring oscillators \cite{Llewellyn1988ringVCO}\text{\color{mygreen}--}\cite{Biereigel2022ringDCO}. Each topology can be employed by considering target performances such as frequency tuning range, power consumption, design area, and phase noise. Among these topologies, this work focuses on the application of ring oscillators. The ring oscillators have been widely employed not only as on-chip clock generators but also for sensor interfaces \cite{Straayer2009AFERingVCO}\text{\color{mygreen}--}\cite{Wall2022AFERingVCO}. For instance, in biopotential recording applications that require a wide dynamic range, a ring oscillator has been leveraged directly as a quantizer in sensor interfaces \cite{Jiang2017BioAFERing}\text{\color{mygreen}--}\cite{Jain2025BioAFERing}.

\subsection{\color{myblue}General Consideration}
The ring oscillator is designed by cascading inverters in either a single-ended form or a differential form. The ring oscillator frequency $f_{ring}$ can be modulated by adjusting its bias current $I_{bias}$, supply voltage $V_{DD}$, and the number of inverters $N_{inv}$ \cite{Docking2003RingFreq}\text{\color{mygreen}--}\cite{Razavi2019RingFreq}. $f_{ring}$ is inversely proportional to $N_{inv}$ since the total phase shift of the loop must be $360{\degree}$ (or integer multiples of $2{\pi}$) and all inverters have the same delay $T_{d}$ at each stage. Therefore, the period of the ring oscillator increases as $N_{inv}$ increases. A higher $V_{DD}$ improves a switching speed, reducing $T_{d}$ and increasing $f_{ring}$. A higher $I_{bias}$ leads to a fast switching speed, reducing $T_{d}$ and increasing $f_{ring}$. By leveraging the frequency modulation depending on these parameters, such as $I_{bias}$, $V_{DD}$, and $N_{inv}$, ring oscillators can be applied to various applications involving phase- and frequency-domain signal processing.

\subsection{\color{myblue}Applications of Ring Oscillators}
In terms of on-chip clock generators, the variations in $V_{DD}$ and $I_{bias}$ directly lead to performance degradation manifested as phase noise and jitter. Therefore, precisely controlled regulators are required to achieve a constant frequency with low phase noise and low jitter. However, from the other point of view, a ring oscillator can operate as an encoder or a modulator by taking an input signal as a voltage or a current and producing a corresponding frequency. For instance, sensor interfaces can be developed by employing ring oscillators as quantizers and combining analog amplifiers with the ring oscillators \cite{Straayer2009AFERingVCO}\text{\color{mygreen}--}\cite{Jain2025BioAFERing}. In other words, $V_{DD}$ or $I_{bias}$ is used as an input signal of the ring oscillator, and $f_{ring}$ changes as the input signal is updated.

In another application, the intrinsic electrical noise of a ring oscillator can be employed in information cryptography. By employing the unpredictable noise generated by a ring oscillator, true random number generators (TRNGs) have been developed \cite{Sunar2007TRNG}\text{\color{mygreen}--}\cite{Gong2019TRNG}. Compared to pseudo-random number generators (PRNGs) that use deterministic algorithms, the TRNGs provide a high level of security by using entropy sources such as thermal noise and clock jitter. As mentioned above, a ring oscillator can be employed in various applications by leveraging frequency dependence on $V_{DD}$ and $I_{bias}$, and its unpredictable noise can also be leveraged in cryptography.

\begin{figure}[h!]
\centering\includegraphics[scale = 0.55]{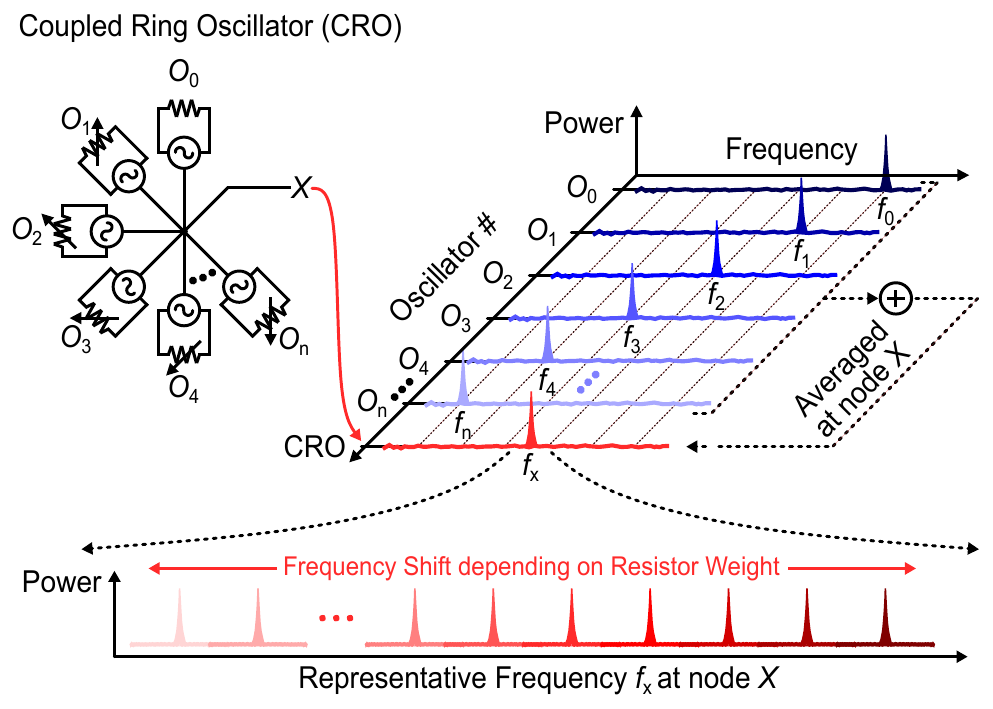}
\captionof{figure}{{\color{myred}\textbf{Frequency synchronization and shift using a coupled ring oscillator with resistive weight control.}} The coupled ring oscillator consists of multiple sub-ring oscillators, $O_{0}$ through $O_{n}$. The representative frequency $f_{x}$ at node $X$ is generated by averaging the power of the sub-ring oscillators. $f_{x}$ shifts depending on the resistive weight control of $O_{0}$ through $O_{n}$.}\label{fig. 1}
\end{figure}

\subsection{\color{myblue}Coupled Ring Oscillator}
This work proposes an application employing ring oscillators, called a coupled ring oscillator (CRO), to modulate a frequency according to resistance control. A CRO is designed with multiple sub-ring oscillators, $O_{0}$ through $O_{n}$, sharing a single node (Fig. \ref{fig. 1}), where the CRO consists of $n+1$ sub-ring oscillators. The frequency of each sub-ring oscillator is determined by adjusting the resistance. Assuming that the sub-ring oscillators, $O_{0}$ through $O_{n}$, are not connected via node $X$ (Fig. \ref{fig. 1}), the oscillators operate with independent frequencies, $f_{0}$ through $f_{n}$. Then, assuming that all the sub-ring oscillators are connected by sharing node $X$, the frequencies of all oscillators are synchronized to a representative frequency $f_{x}$ (i.e., $\{f_{0},f_{1}{\cdots}f_{n}\}{\rightarrow}f_{x}$). In this synchronization mode, all the independent frequencies from $f_{0}$ to $f_{n}$ are shifted to $f_{x}$, and the resistive weight of each sub-ring oscillator contributes to the average power through node $X$, adjusting $f_{x}$ accordingly (Fig. \ref{fig. 1}). Therefore, a CRO operates as an encoder or a modulator, generating a frequency according to updated resistive weights from sub-ring oscillators. In other words, each sub-ring oscillator performs a bitwise operation by tuning the resistance, and a CRO generates a binary-coded result as a frequency. 
\section{\color{myblue}\Large{P}\large{ROPOSED} \Large{C}\large{ONCEPT}}
\begin{figure}[h!]
\centering\includegraphics[scale = 0.5]{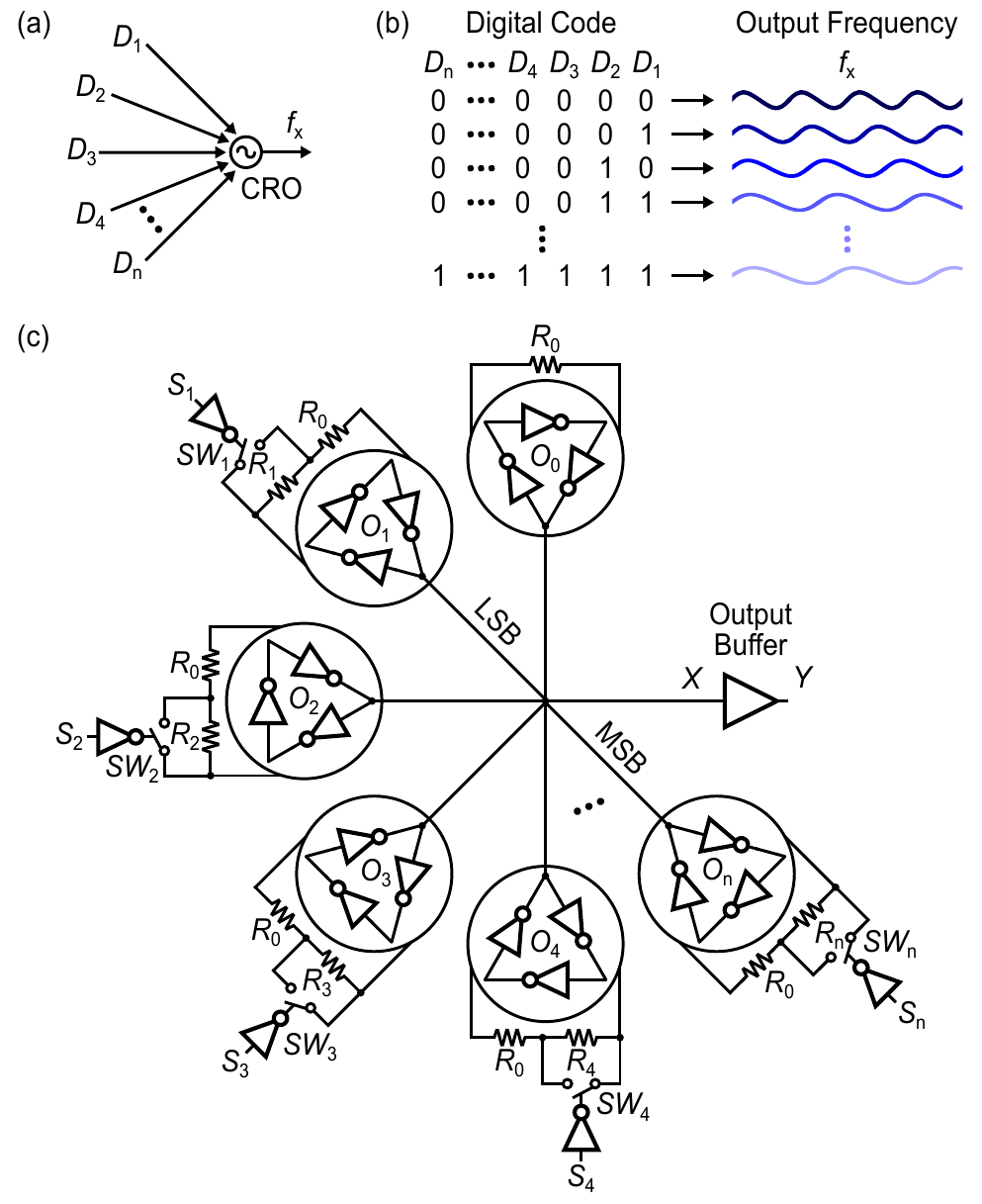}
\caption{{\color{myred}\textbf{Coupled ring oscillator (CRO).}} (a) Symbol of the CRO. (b) Binary code to frequency conversion. (c) Schematic of the CRO with an output buffer.}\label{fig. 2}
\end{figure}

The details of a CRO are described in Fig. \ref{fig. 2}. The CRO generates a representative frequency $f_{x}$ at node $X$ according to the input digital bits, $D_{1}$ through $D_{n}$, where $D_{1}$ and $D_{n}$ are the least significant bit (LSB) and the most significant bit (MSB), respectively (Fig. \ref{fig. 2}(a)). The bits, $D_{1}$ through $D_{n}$, are binary-coded to generate inversely proportional $f_{x}$ (Fig. \ref{fig. 2}(b)). The CRO consists of $n+1$ sub-ring oscillators, $O_{0}$ through $O_{n}$, by sharing node $X$ (Fig. \ref{fig. 2}(c)). $O_{1}$ and $O_{n}$ perform bitwise operations related to the LSB and the MSB, respectively. $O_{0}$ is the bias oscillator consisting of a three-stage ring oscillator and a bias resistor $R_{0}$. $O_{1}$ to $O_{n}$ are the active oscillators, where each active oscillator is implemented by combining a three-stage ring oscillator, a bias resistor $R_{0}$, one of the active resistors $R_{1}$ to $R_{n}$, a switch, and an inverter.

In Figs. \ref{fig. 2}(b) and (c), the digital code, $D_{1}$ through $D_{n}$, corresponds to the switch signals, $S_{1}$ through $S_{n}$. Assuming that the resistor values $R_{0}$ through $R_{n}$ are sufficiently smaller than $1{\,}\mathrm{T}\ohm$ and the switches used in the CRO are ideal (e.g., the on-resistance is $1{\,}\ohm$ and its off-resistance is $1{\,}\mathrm{T}\ohm$), the effective resistance connected to $O_{n}$ is $R_{0}$ if $S_{n}$ is logic low. On the contrary, the effective resistance becomes $R_{0}+R_{n}$ when $S_{n}$ is logic high. The logic low of a switch contributes to a higher value of $f_{x}$, and the logic high of a switch contributes to a lower value of $f_{x}$ in each sub-ring oscillator. Accordingly, $f_{x}$ of the CRO is inversely proportional to the input code as shown in Fig. \ref{fig. 2}(b).

By scaling the number of sub-ring oscillators shown in Fig. \ref{fig. 2}(c) according to the required frequency resolution, the CRO can be employed as a digital-to-frequency converter for applications such as frequency-hopping spread spectrum (FHSS), phase-locked loop (PLL), and frequency modulation in radio-frequency (RF) communication. In addition, the CRO can be used as an analog front-end by replacing the resistor connected to each sub-ring oscillator with a resistive sensor that changes its resistance value in response to the physical environment. This work focuses on the frequency synchronization analysis using the CRO, i.e., $\{f_{0},f_{1}{\cdots}f_{n}\}{\rightarrow}f_{x}$ as described in Fig. \ref{fig. 1}. Compared to the frequency synchronization circuit model \cite{Lee2026Sync} developed by combining the cross-coupled transconductance pair and RLC circuit model \cite{Lee2026Osc}, the synchronization model in this work is developed employing inverter chains and resistors.

\subsection{\color{myblue}Schematic of a CRO}
\begin{figure}[h!]
\centering\includegraphics[scale=0.5]{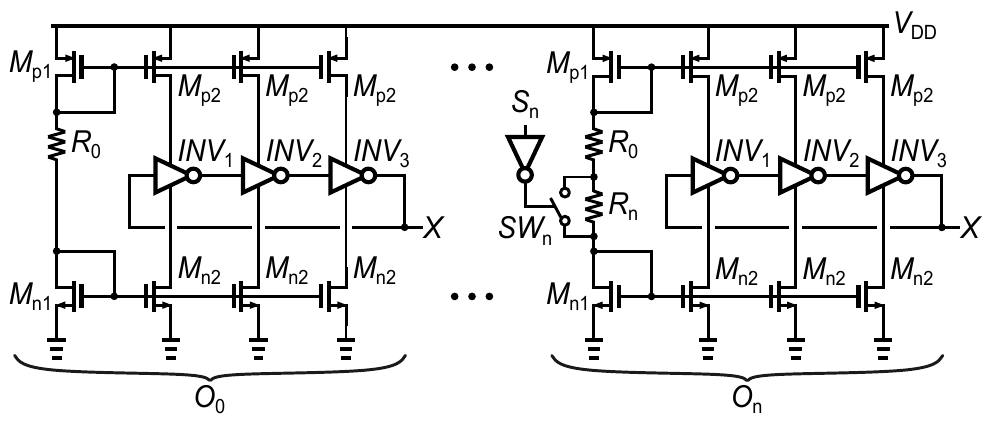}
\caption{{\color{myred}\textbf{Schematic of a CRO.}} $O_{0}$ is the bias oscillator and $O_{n}$ is the active oscillator. Active sub-ring oscillators $O_{1}$ through $O_{n-1}$ are identical to $O_{n}$ in every way except for using different active resistors.}\label{fig. 3}
\end{figure}

The overall schematic of a CRO is shown in Fig. \ref{fig. 3} and is driven using a supply voltage $V_{DD}$ of $1.2{\,}\mathrm{V}$. $O_{0}$ is the bias sub-ring oscillator, and $O_{1}$ to $O_{n}$ are the active sub-ring oscillators (note that $O_{1}$ is not drawn in Fig. \ref{fig. 3}). Each active sub-ring oscillator is designed by employing inverters $INV_{1}$ to $INV_{3}$, bias-related transistors ($M_{p1}$, $M_{p2}$, $M_{n1}$, and $M_{n2}$), a bias resistor $R_{0}$, one of the active resistors $R_{1}$ to $R_{n}$, a switch, and a switch-driving inverter. The design of $O_{0}$ is the same as $O_{1}$ through $O_{n}$ except for the absence of an active resistor, a switch, and a switch-driving inverter. The active resistors $R_{1}$ to $R_{n}$ have different values to make a binary-weighted $f_{x}$ according to the variation of $S_{1}$ to $S_{n}$ as shown in Fig. \ref{fig. 2}.

The operation of the proposed CRO is verified in Cadence Virtuoso Studio (IC23.1-64b.43) using a $55{\,}\mathrm{nm}$ CMOS process design kit. The device sizes of the CRO shown in Fig. \ref{fig. 3} are as follows: (1) $M_{p1}$, $M_{p2}$, $M_{n1}$, and $M_{n2}$ are designed with $W/L=0.9{\,}\mu\mathrm{m}/60{\,}\mathrm{nm}$; (2) $INV_{1}$ through $INV_{3}$ are designed with $W/L_{pmos}=0.34{\,}\mu\mathrm{m}/60{\,}\mathrm{nm}$ and $W/L_{nmos}=0.15{\,}\mu\mathrm{m}/60{\,}\mathrm{nm}$; and (3) the switch-driving inverters for $O_{1}$ through $O_{n}$ are designed with $W/L_{pmos}=0.34{\,}\mu\mathrm{m}/60{\,}\mathrm{nm}$ and $W/L_{nmos}=0.15{\,}\mu\mathrm{m}/60{\,}\mathrm{nm}$. The ideal switches (e.g., $SW_{n}$ in Fig. \ref{fig. 3}) described in Fig. \ref{fig. 2}(c) are connected in parallel with active resistors for $O_{1}$ to $O_{n}$ (on-resistance $=1{\,}\ohm$ and off-resistance $=1{\,}\mathrm{T}\ohm$). $R_{0}$ is used as $10{\,}\mathrm{k}\ohm$ for $O_{0}$ to $O_{n}$. The details of active resistors from $R_{1}$ to $R_{n}$ are discussed in the following section.

Although the output buffer shown in Fig. \ref{fig. 2}(c) is not drawn in Fig. \ref{fig. 3}, the entire simulation results in this paper are obtained by including the buffer designed to drive a capacitive load of $500{\,}\mathrm{fF}$. As shown in Figs. \ref{fig. 2}(c) and 3, each sub-ring oscillator is implemented using three inverters, resulting in an operating frequency in the range of a few $\mathrm{GHz}$. In Fig. \ref{fig. 3}, $O_{0}$ to $O_{n}$ are coupled via node $X$, and the representative frequency $f_{x}$ at node $X$ oscillates in the range of a few $\mathrm{GHz}$.

\subsection{\color{myblue}Frequency Synchronization}
\begin{figure}[h!]
\centering\includegraphics[scale = 0.5]{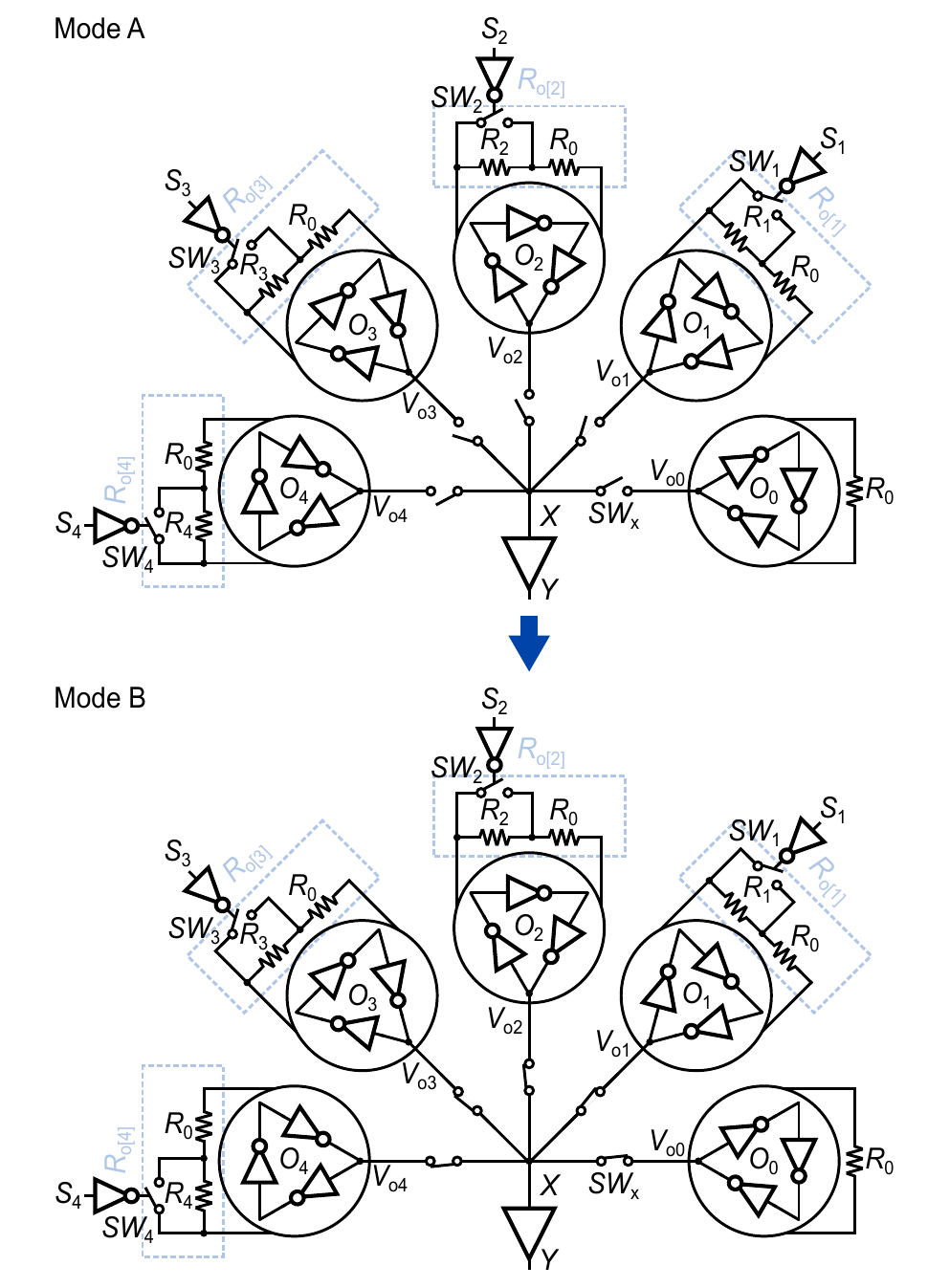}
\caption{{\color{myred}\textbf{Frequency synchronization of a $4$-bit CRO.}} Independent mode when $SW_{x}$ is open (Mode A), and coupling mode when $SW_{x}$ is closed (Mode B).}\label{fig. 4}
\end{figure}

Fig. \ref{fig. 4} shows the synchronization of a CRO as all the sub-ring oscillators are coupled by activating a switch $SW_{x}$. In Fig. \ref{fig. 4}, the $4$-bit CRO is implemented using five sub-ring oscillators. The switch $SW_{x}$ is used to couple all sub-ring oscillators $O_{0}$ through $O_{4}$. $S_{1}$ to $S_{4}$ correspond to the input digital code that controls a representative frequency $f_{x}$, where $S_{1}$ is the LSB and $S_{4}$ is the MSB.

As shown in Fig. \ref{fig. 4}, as the $SW_{x}$ state changes from open to closed, the configuration of all the sub-ring oscillators changes from the independent mode (Mode A) to the coupling mode (Mode B). Assuming that the on-resistance and off-resistance of ideal switches $SW_{1}$ to $SW_{4}$ are expressed as $R_{sw}$ (note that $SW_{1}$ to $SW_{4}$ mean the ideal switches connected in parallel with active resistors, e.g., $SW_{n}$ in Fig. \ref{fig. 3}), the equivalent resistances $R_{o[1]}$ through $R_{o[4]}${\textemdash}connected to $O_{1}$ to $O_{4}$ shown in Fig. \ref{fig. 4}{\textemdash}are defined as

\begin{align}
R_{o[1]}&=\left[\underbrace{\left(2^{1}{\cdot}R_{u}+R_{\lambda[1]}\right)}_{R_{1}}||R_{sw}\right]+R_{0}
\end{align}

\begin{align}
R_{o[2]}&=\left[\underbrace{\left(2^{2}{\cdot}R_{u}+R_{\lambda[2]}\right)}_{R_{2}}||R_{sw}\right]+R_{0}\\
R_{o[3]}&=\left[\underbrace{\left(2^{3}{\cdot}R_{u}+R_{\lambda[3]}\right)}_{R_{3}}||R_{sw}\right]+R_{0}\\
R_{o[4]}&=\left[\underbrace{\left(2^{4}{\cdot}R_{u}+R_{\lambda[4]}\right)}_{R_{4}}||R_{sw}\right]+R_{0}
\end{align}

{\noindent}where the equivalent resistances, $R_{o[1]}$ to $R_{o[4]}$, are described within the dotted boxes in Fig. \ref{fig. 4}. $R_{1}$ through $R_{4}$ are respectively expressed as $2^{1}{\cdot}R_{u}+R_{\lambda[1]}$ through $2^{4}{\cdot}R_{u}+R_{\lambda[4]}$ in Equations (1) through (4).

$R_{o[1]}$ to $R_{o[4]}$ are set to achieve a binary-weighted value for $f_{x}$ according to the input code, $S_{1}$ through $S_{4}$ described in Fig. \ref{fig. 4}. Equations (1) to (4) can be reduced to the following generalized form:

\begin{align}
R_{o[\alpha]}=\left[\underbrace{\left(2^{\alpha}{\cdot}R_{u}+R_{\lambda[\alpha]}\right)}_{R_{\alpha}}||R_{sw}\right]+R_{0}
\end{align}

{\noindent}where ${\alpha}$ is the oscillator index, $R_{u}$ is the unit resistor set to $1{\,}\mathrm{k}\ohm$, and $R_{\lambda[\alpha]}$ indicates the effect of nonlinearity. $R_{\lambda[\alpha]}$ is the empirically obtained parameter through simulations in Cadence Virtuoso Studio and is set as follows: $R_{\lambda[1]}=0{\,}\ohm$, $R_{\lambda[2]}=0{\,}\ohm$, $R_{\lambda[3]}=3{\,}\mathrm{k}\ohm$, and $R_{\lambda[4]}=18{\,}\mathrm{k}\ohm$. In Equation (5), assuming that $R_{sw}=1{\,}\ohm$ when a switch is turned on and $R_{sw}=1{\,}\mathrm{T}\ohm$ when a switch is turned off, $R_{o[\alpha]}{\,\approx\,}R_{0}$ at switch-on and $R_{o[\alpha]}{\,\approx\,}(2^{\alpha}{\cdot}R_{u}+R_{\lambda[\alpha]})+R_{0}$ at switch-off.

\begin{figure}[h!]
\centering\includegraphics[scale = 0.5]{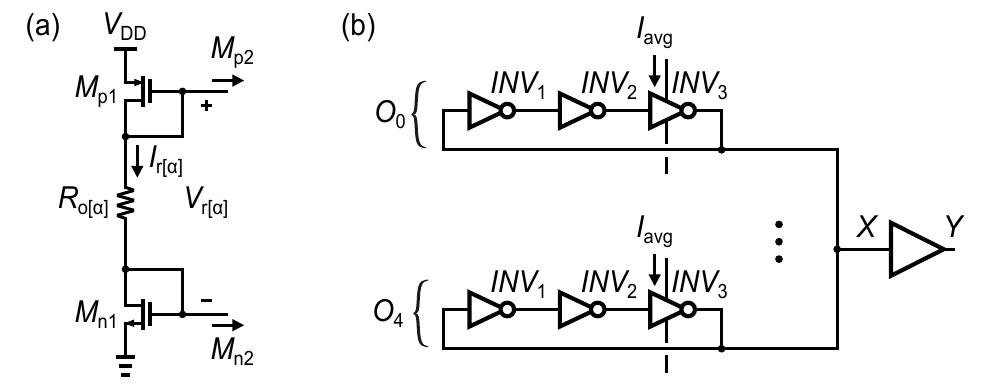}
\caption{{\color{myred}\textbf{Bias current for sub-ring oscillators.}} (a) Generalized bias circuit of each sub-ring oscillator (note that ${\alpha}$ is the oscillator index, e.g., $\alpha=0${\textendash}$4$ in the $4$-bit CRO). (b) Output stage of the $4$-bit CRO in the coupling mode.}\label{fig. 5}
\end{figure}

Fig. \ref{fig. 5}(a) shows the generalized bias circuit of $O_{0}$ through $O_{n}$ shown in Fig. \ref{fig. 3}. Fig. \ref{fig. 5}(b) describes the output stage of the $4$-bit CRO in the coupling mode (Mode B in Fig. \ref{fig. 4}). $I_{avg}$ is the average bias current of an inverter in each sub-ring oscillator. In this coupling mode, all the sub-ring oscillators are driven using the same bias current, thereby generating a synchronized (or representative) frequency $f_{x}$.

In the independent mode (Mode A in Fig. \ref{fig. 4}), the bias current $I_{r[\alpha]}$ for $INV_{1}$ through $INV_{3}$ is defined as $V_{r[\alpha]}/R_{o[\alpha]}$, as shown in Fig. \ref{fig. 5}(a), where $V_{r[\alpha]}=V_{r[\alpha]+}-V_{r[\alpha]-}$. Note that the bias current consumed by an inverter is equal to $I_{r[\alpha]}$ since the device sizes of $M_{p1}$ and $M_{n1}$ are identical to $M_{p2}$ and $M_{n2}$, respectively, as mentioned earlier. $I_{r[\alpha]}$ is employed for $O_{1}$ to $O_{4}$ while the inverter bias current of $O_{0}$ is defined as $I_{r[0]}=V_{r[0]}/R_{0}$.

As $R_{o[\alpha]}$ increases, $I_{r[\alpha]}$ decreases while the voltage difference between $V_{r[\alpha]+}$ and $V_{r[\alpha]-}$ increases due to the current equations of $M_{p1}$ and $M_{n1}$. Conversely, when $R_{o[\alpha]}$ decreases, $V_{r[\alpha]+}$ and $V_{r[\alpha]-}$ act in the opposite direction to their previous operation, causing $I_{r[\alpha]}$ to increase. In other words, assuming that $M_{p1}$ and $M_{n1}$ in Fig. \ref{fig. 5}(a) operate in the strong inversion, the bias current $I_{r[\alpha]}${\textemdash}copied to $INV_{1}$, $INV_{2}$, and $INV_{3}${\textemdash}is set as follows:

\begin{align}
I_{r[\alpha]}&=\frac{V_{r[\alpha]+}-V_{r[\alpha]-}}{R_{o[\alpha]}}
\end{align}

\begin{align}
=&\frac{1}{2}{\mu_{p}}{C_{ox}}\left(\frac{W}{L}\right)_{pmos}\left(V_{DD}-V_{r[\alpha]+}-V_{thp}\right)^{2}\\
=&\frac{1}{2}{\mu_{n}}{C_{ox}}\left(\frac{W}{L}\right)_{nmos}\left(V_{r[\alpha]-}-V_{thn}\right)^{2}
\end{align}

{\noindent}where $\mu_{p}$ and $\mu_{n}$ mean the mobilities of $p$- and $n$-type MOSFETs, respectively; $C_{ox}$ is the gate-oxide capacitance per unit area, $V_{thp}$ and $V_{thn}$ are respectively the threshold voltages of $p$- and $n$-type MOSFETs; and the device sizes of $M_{p1}$ and $M_{n1}$ are identical, i.e., $W/L_{pmos}=W/L_{nmos}$.

As the configuration of a $4$-bit CRO changes from Mode A to Mode B (Fig. \ref{fig. 4}), the output stage of $O_{0}$ through $O_{4}$ can be described as shown in Fig. \ref{fig. 5}(b). By sharing node $X$, the drain terminal (or output) of $INV_{3}$ in each sub-ring oscillator shows synchronized current flow, and the synchronized signal at node $X$ drives the gate terminal (or input) of $INV_{1}$. Accordingly, the bias current of $INV_{1}$ through $INV_{3}$ are updated to the average current $I_{avg}$, and the behavior of inverters in $O_{0}$ through $O_{4}$ are synchronized (Fig. \ref{fig. 5}(b)). Assuming that the currents of $M_{p1}$ and $M_{n1}$ are equally copied to $M_{p2}$ and $M_{n2}$, as shown in Fig. \ref{fig. 3}, the current flowing through $INV_{3}$ is obtained by averaging the currents flowing through each bias branch (Fig. \ref{fig. 5}(a)) in $O_{0}$ through $O_{n}$ with the total number of sub-ring oscillators, $n+1$. Accordingly, $I_{avg}$ is expressed as follows,

\begin{align}
\left(\underbrace{\frac{V_{r[0]}}{R_{0}}}_{O_{0}}+\underbrace{\frac{V_{r[1]}}{R_{o[1]}}}_{O_{1}}+{\cdots}+\underbrace{\frac{V_{r[n]}}{R_{o[n]}}}_{O_{n}}\right)\frac{1}{n+1}
\end{align}

{\noindent}where $n$ is the number of active sub-ring oscillators, $V_{r[0]}/R_{0}$ is the current flowing through $R_{0}$ of $O_{0}$, and $V_{r[n]}/R_{o[n]}$ is the current flowing through $R_{o[n]}$ in the $n$th sub-ring oscillator. Since the $4$-bit CRO is employed in this work, $n=4$. When converting the resistance to the conductance by using $G_{0}=1/R_{0}$ and $G_{o[n]}=1/R_{o[n]}$, $I_{avg}$ can be modified as

\begin{align}
\frac{G_{0}V_{r[0]}+G_{o[1]}V_{r[1]}+{\cdots}+G_{o[n]}V_{r[n]}}{n+1}
\end{align}

As shown in Equation (5), the conductances $G_{o[1]}$ through $G_{o[n]}$ are set as inverse multiples of $2$, $I_{avg}$ is modulated as a binary-weighted value by controlling $R_{sw}$ according to the input code $S_{1}$ through $S_{4}$, and the synchronized (or representative) frequency $f_{x}$ shifts according to the change of $I_{avg}$. In $I_{avg}$ shown in Equation (10), $G_{o[1]}V_{r[1]}$ and $G_{o[n]}V_{r[n]}$ contribute to the LSB and the MSB, respectively.

\begin{figure}[h!]
\centering\includegraphics[scale = 0.5]{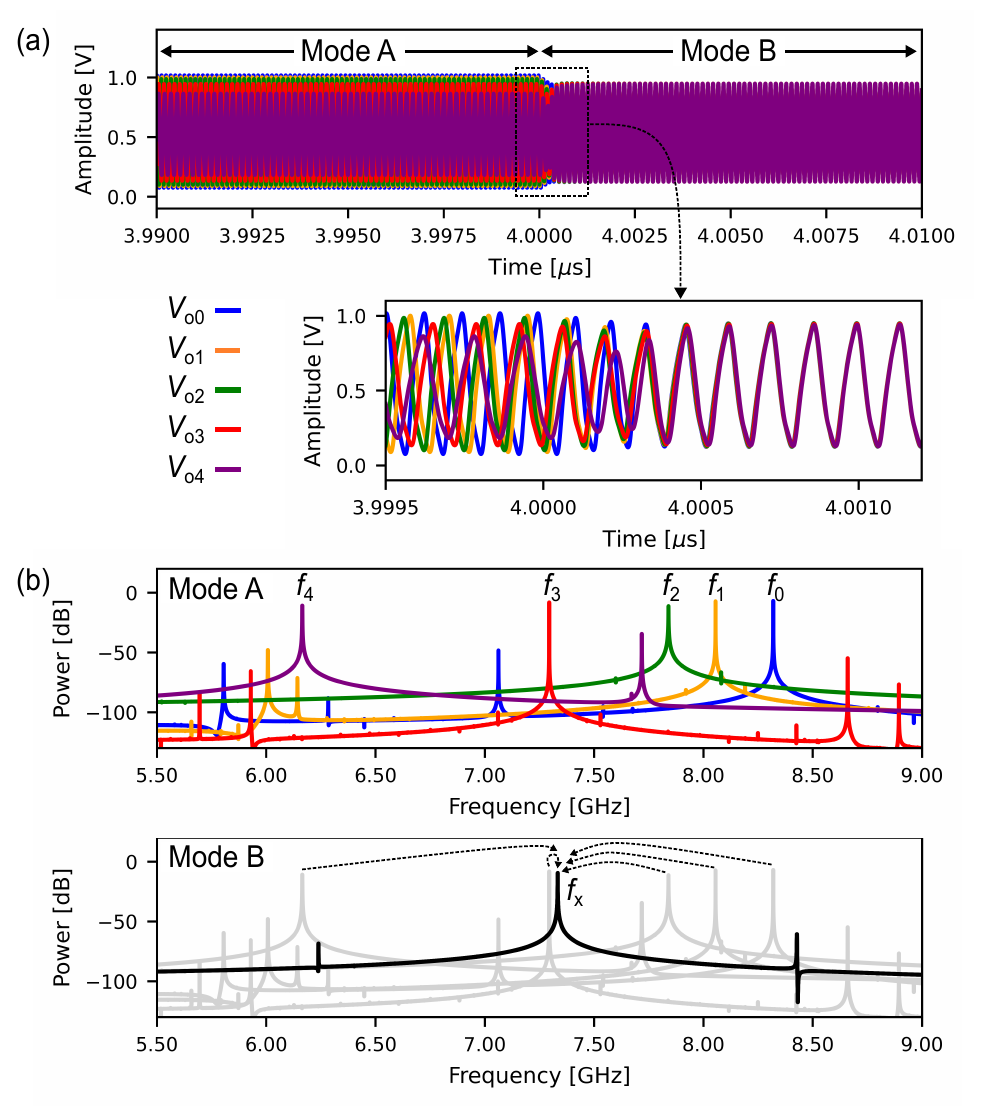}
\caption{{\color{myred}\textbf{Frequency transition of the $4$-bit CRO as the configuration changes from Mode A to Mode B.}} (a) Transient response, $V_{o0}$ through $V_{o4}$, at the $INV_{3}$ output of each sub-ring oscillator as the CRO configuration changes from Mode A to Mode B. As the CRO is configured in Mode B, the waveforms are synchronized in phase, frequency, and amplitude. (b) Frequency response, $f_{0}$ through $f_{4}$, converted from $V_{o0}$ through $V_{o4}$. The gray and black lines show the frequency transition as the sub-ring oscillators are synchronized.}\label{fig. 6}
\end{figure}

Fig. \ref{fig. 6}(a) shows the transient response at the output of $INV_{3}$ for each sub-ring oscillator (as shown in Fig. \ref{fig. 3}) when the configuration of the $4$-bit CRO changes from the independent mode (Mode A) to the coupling mode (Mode B). $V_{o0}$ to $V_{o4}$ correspond to the output voltages of sub-ring oscillators shown in Fig. \ref{fig. 4}. Note that $V_{o0}$ to $V_{o4}$ indicate the outputs of $INV_{3}$ from $O_{0}$ to $O_{4}$ in Fig. \ref{fig. 5}(b). As the configuration changes to Mode B by turning $SW_{x}$ on, the oscillation waveforms are synchronized in phase, frequency, and amplitude (Fig. \ref{fig. 6}(a)). When $4$ bits of the input code (i.e., $S_{1}$ to $S_{4}$) are set to logic high and $SW_{x}$ is turned off as shown in Mode A of Fig. \ref{fig. 4}, all the sub-ring oscillators generate the waveforms with different frequencies according to $R_{o[\alpha]}$ (i.e., $R_{o[1]}$ to $R_{o[4]}$) as shown in Mode A of Fig. \ref{fig. 6}(a). As $SW_{x}$ is turned on while maintaining the input code as logic high (Mode B of Fig. \ref{fig. 4}), all waveforms are synchronized by averaging the signals according to Equation (9), as shown in Mode B of Fig. \ref{fig. 6}(a).

Fig. \ref{fig. 6}(b) shows the frequency response obtained using the transient waveforms shown in Fig. \ref{fig. 6}(a), with the input code (i.e., $S_{1}$ to $S_{4}$) maintained at logic high. As the operating current of the CRO is averaged by turning $SW_{x}$ on, the frequencies ($f_{3}$ and $f_{4}$) in the lower band shift to the higher band, and the frequencies ($f_{0}$, $f_{1}$, and $f_{2}$) in the higher band move to the lower band. At the bottom of Fig. \ref{fig. 6}(b), the frequencies of the sub-ring oscillators in the independent mode (Mode A) are shown in gray, and the synchronized frequency $f_{x}$ is shown in black, which shows how each waveform of a sub-ring oscillator is updated in the frequency domain as it is synchronized. At the top of Fig. \ref{fig. 6}(b), $f_{0}$ to $f_{4}$ correspond to the frequency spectrum of $V_{o0}$ to $V_{o4}$, respectively.

\subsection{\color{myblue}Frequency Modulation}
\begin{figure}[h!]
\centering\includegraphics[scale = 0.5]{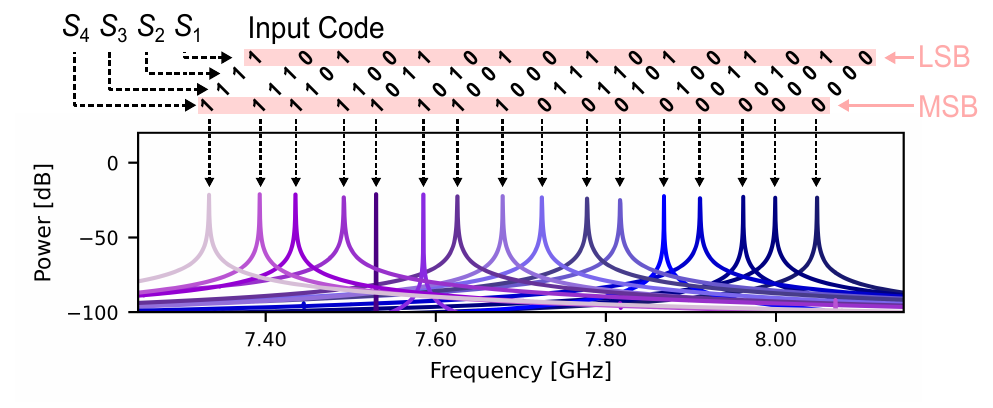}
\caption{{\color{myred}\textbf{Modulation of the synchronized frequency depending on the input code $S_{4}S_{3}S_{2}S_{1}$.}} The frequency spectrum at node $Y$ of the $4$-bit CRO changes while updating the input code from $0000$ to $1111$.}\label{fig. 7}
\end{figure}

In the coupling mode (Mode B in Fig. \ref{fig. 4}), the synchronized frequency of the $4$-bit CRO is modulated by the binary-weighted input code of $S_{1}$ through $S_{4}$. When the resistors of the $4$-bit CRO are set as defined in Equations (1) to (4) while setting $R_{0}$ to $10{\,}\mathrm{k}\ohm$, Fig. \ref{fig. 7} shows the frequency response observed at node $Y$, the buffer output shown in Fig. \ref{fig. 4}. When the input code $S_{4}S_{3}S_{2}S_{1}$ is set to $0000$ (Fig. \ref{fig. 7}), the synchronized frequency is modulated to $8.0484{\,}\mathrm{GHz}$. If the code increases to $1111$ in binary order, the frequency is updated with a step of $47{\,}\mathrm{MHz}$, reaching $7.3336{\,}\mathrm{GHz}$. Note that $S_{4}$ and $S_{1}$ are the MSB and the LSB, respectively.

\begin{figure}[h!]
\centering\includegraphics[scale = 0.5]{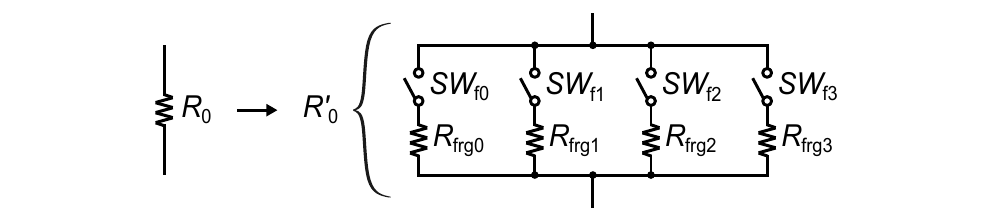}
\caption{{\color{myred}\textbf{Modified $R_{0}$.}} Parallel connection of resistors.}\label{fig. 8}
\end{figure}

The frequency tuning range of a CRO can be controlled by modifying a bias resistor $R_{0}$ shown in Equations (1) to (4). As presented in Equation (5), $R_{o[\alpha]}$ includes $R_{0}$ regardless of $R_{sw}$, meaning that $R_{0}$ determines the offset frequency. When $R_{0}$ is modified to the parallel combination as $R'_{0}$ in the sub-ring oscillators $O_{0}$ to $O_{4}$ (Fig. \ref{fig. 4}), the average current $I_{avg}$ is accordingly updated, changing the offset frequency. The configuration of $R'_{0}$ is described in Fig. \ref{fig. 8} using four control switches ($SW_{f0}$ to $SW_{f3}$) and four resistor fragments ($R_{frg0}$ to $R_{frg3}$).

Each fragment is set as follows: $R_{frg0}=10{\,}\mathrm{k}\ohm$, $R_{frg1}=12{\,}\mathrm{k}\ohm$, $R_{frg2}=14{\,}\mathrm{k}\ohm$, and $R_{frg3}=16{\,}\mathrm{k}\ohm$. $R'_{0}$ is driven by activating only one among $R_{frg0}$ to $R_{frg3}$ and its resistance is modeled as follows:

\begin{align}
R'_{0}&=R_{p0}||R_{p1}||R_{p2}||R_{p3}\\
R_{p0}&=R_{frg0}+R_{sw_{f}}\\
R_{p1}&=R_{frg1}+R_{sw_{f}}\\
R_{p2}&=R_{frg2}+R_{sw_{f}}\\
R_{p3}&=R_{frg3}+R_{sw_{f}}
\end{align}

{\noindent}where $R_{sw_{f}}$ represents the resistance of $SW_{f0}$ through $SW_{f3}$ as a switch is turned on and off. $R_{sw_{f}}=1{\,}\ohm$ and $R_{sw_{f}}=1{\,}\mathrm{T}\ohm$ when the switch is turned on and off, respectively. The equivalent resistance of each branch shown in Fig. \ref{fig. 8} is modeled as $R_{p0}$ through $R_{p3}$ in Equations (12) to (15). Looking at the $R_{p0}$ operation, when $SW_{f0}$ is on, $R_{p0}$ can be approximated by $R_{frg0}$, and when $SW_{f0}$ is off, it exhibits very large resistance. Assuming that only one switch among $SW_{f0}$ through $SW_{f3}$ is driven in the operation of $R'_{0}$, $R'_{0}$ is represented as one of $R_{frg0}$ through $R_{frg3}$ by turning on one of the four switches and turning off the remaining three switches described in Fig. \ref{fig. 8}.

\begin{figure}[h!]
\centering\includegraphics[scale = 0.5]{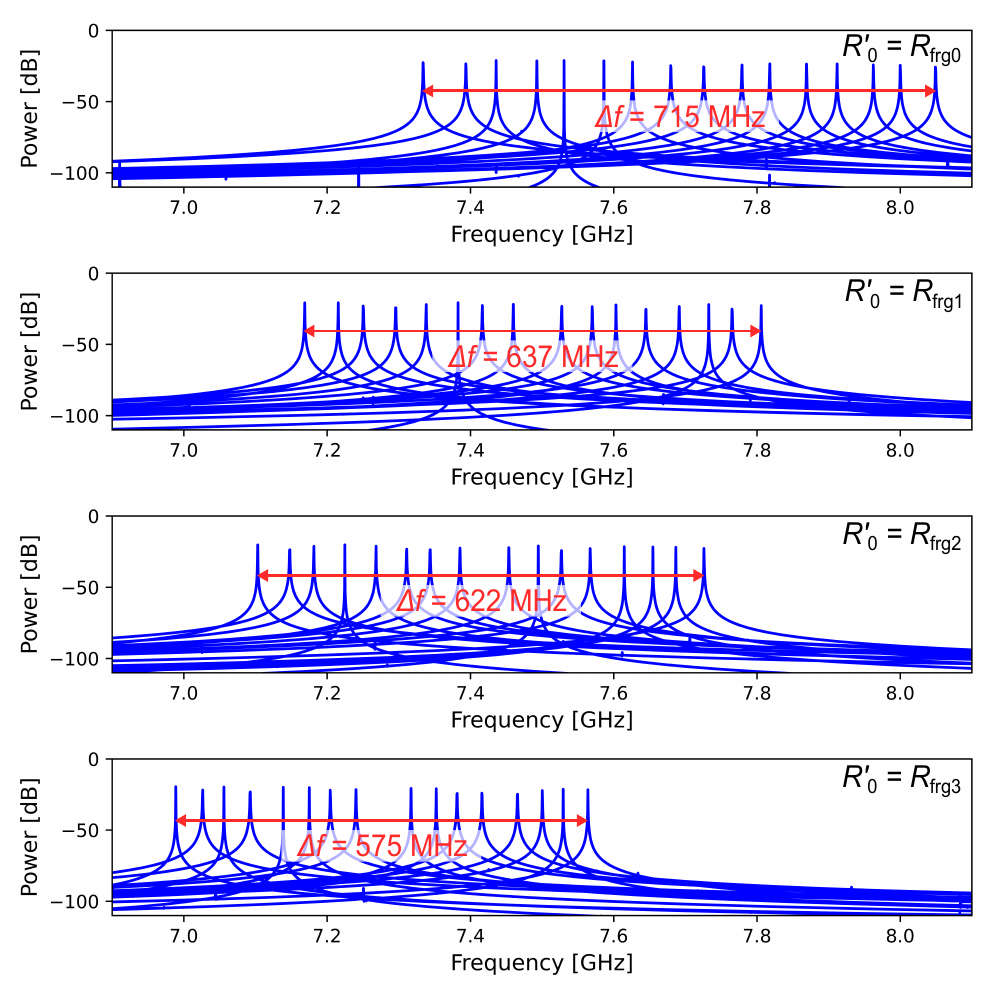}
\caption{{\color{myred}\textbf{Frequency modulation according to the control of $R'_{0}$.}} Frequency spectrum of the $4$-bit CRO when $R'_{0}$ is updated from $R_{frg0}$ (top) to $R_{frg3}$ (bottom).}\label{fig. 9}
\end{figure}

Fig. \ref{fig. 9} shows the frequency spectrum of the $4$-bit CRO while controlling $R'_{0}$ and updating the input code. The frequency spectrum is observed at node $Y$, which is the buffer output shown in Fig. \ref{fig. 4}. Note that since the same bias resistor is used, the spectrum in Fig. \ref{fig. 9}(top) is almost identical to the result in Fig. \ref{fig. 7}. When $R'_{0}$ is set to $R_{frg0}$ and the input code $S_{4}S_{3}S_{2}S_{1}$ is updated from $0000$ to $1111$, the synchronized frequency changes from $8.0492{\,}\mathrm{GHz}$ to $7.3340{\,}\mathrm{GHz}$, resulting in a maximum-to-minimum frequency (${\Delta}f$) of $715{\,}\mathrm{MHz}$. When $R'_{0}$ is set to $R_{frg1}$, ${\Delta}f$ becomes $637{\,}\mathrm{MHz}$ while the synchronized frequency changes from $7.8060{\,}\mathrm{GHz}$ to $7.1688{\,}\mathrm{GHz}$. As $R'_{0}$ is modified from $R_{frg0}$ to $R_{frg3}$, the frequency tuning range is accordingly shifted, however, ${\Delta}f$ is also modified nonlinearly.

The nonlinearity in the CRO operation manifests itself in frequency modulation due to the following reasons: (1) in Fig. \ref{fig. 5}(a), the current flowing through $R_{o[\alpha]}$ shows a nonlinear change due to $M_{p1}$ and $M_{n1}$ even if $R_{o[\alpha]}$ is linearly controlled; (2) the nonlinear current modulation of $M_{p1}$ and $M_{n1}$ directly leads to nonlinear frequency modulation; and (3) when copying the bias current from $M_{p1}$ (or $M_{n1}$) to $M_{p2}$ (or $M_{n2}$), the current is not copied exactly in one-to-one ratio even if the same device size is used for $M_{p1}$ (or $M_{n1}$) and $M_{p2}$ (or $M_{n2}$).

Due to the nonlinear features above, the CRO produces the nonlinear frequency modulation that depends on the linearly varying input code $S_{4}S_{3}S_{2}S_{1}$. Therefore, the proper $R_{\lambda[\alpha]}$, such as $R_{\lambda[1]}$ through $R_{\lambda[4]}$, should be employed for each $R_{o[\alpha]}$ to compensate for nonlinearity according to the selected $R_{u}$ and $R_{0}$, as expressed in Equations (1) to (4). In Fig. \ref{fig. 7}, the $4$-bit CRO generates a linearly modulated frequency depending on the input code by employing the following conditions: $R_{\lambda[1]}=0{\,}\ohm$, $R_{\lambda[2]}=0{\,}\ohm$, $R_{\lambda[3]}=3{\,}\mathrm{k}\ohm$, and $R_{\lambda[4]}=18{\,}\mathrm{k}\ohm$.

For the same reason as above, ${\Delta}f$ is slightly reduced as $R'_{0}$ is updated as shown in Fig. \ref{fig. 9}. This is also because the same $R_{u}$ and $R_{\lambda[\alpha]}$ are used over $R_{frg0}$ through $R_{frg3}$. Therefore, to maintain constant ${\Delta}f$ over $R_{frg0}$ through $R_{frg3}$, $R_{u}$ and $R_{\lambda[\alpha]}$ should also be scaled according to the change of $R'_{0}$. In addition to the above three reasons, the switch size connected to $R_{o[\alpha]}$ also affects the nonlinearity of frequency modulation. This is because the switch size determines the on-resistance and off-resistance, which causes $R_{o[\alpha]}$ to change nonlinearly as the switch is turned on and off. In Equation (5), the switch resistance $R_{sw}$ imposes the nonlinearity on changing $R_{o[\alpha]}$. Therefore, to make a frequency modulation linearly according to the input code, the optimized $R_{\lambda[\alpha]}$ and $R_{sw}$ (or switch size) should be employed according to the selected $R_{u}$ and $R_{0}$ (or $R'_{0}$). 
\section{\color{myblue}\Large{E}\large{XTENDED} \Large{C}\large{RO}}
\begin{figure}[h!]
\centering\includegraphics[scale = 0.5]{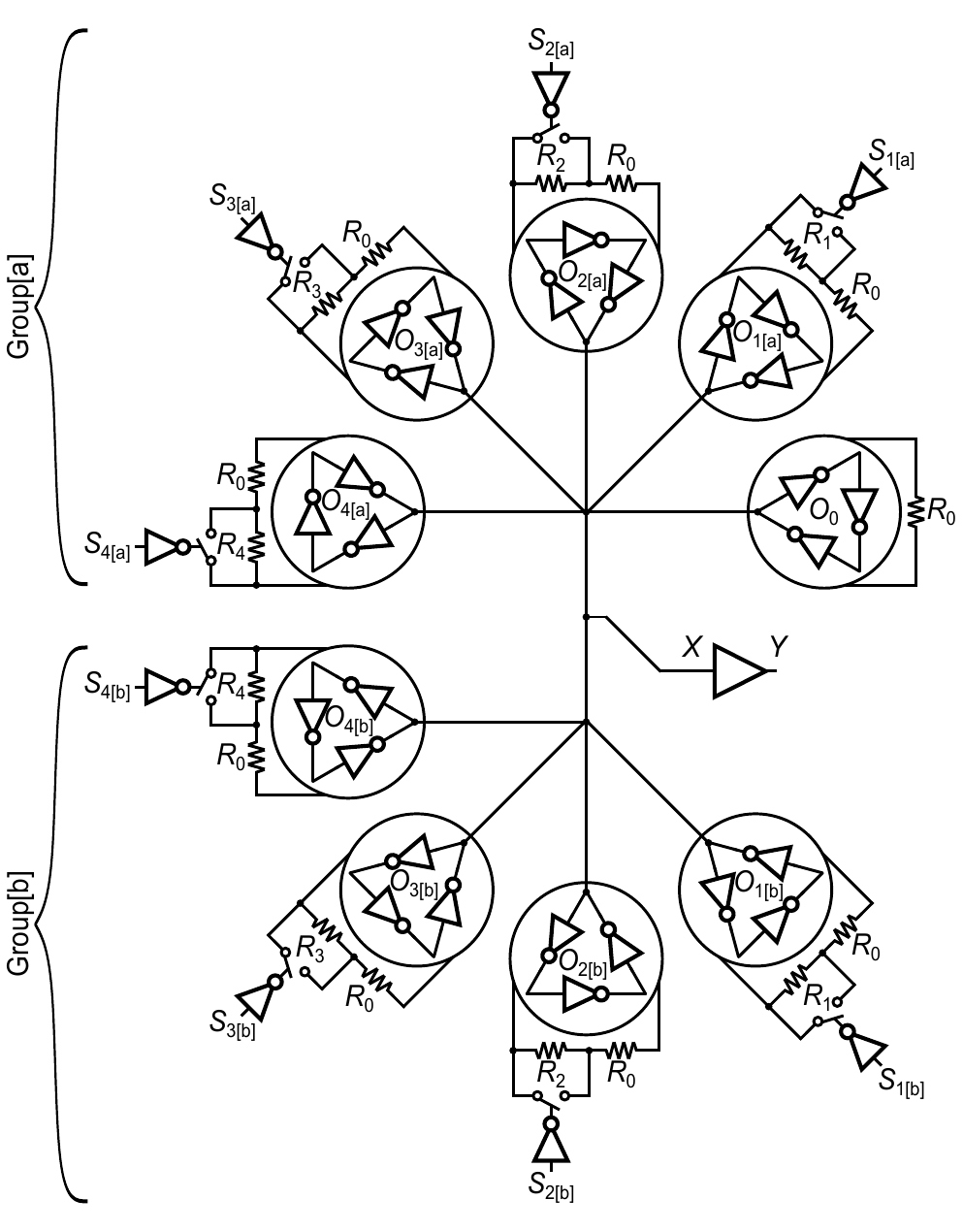}
\caption{{\color{myred}\textbf{Extended CRO.}} Frequency combiner with two input codes of $Code[a]$ ($S_{4[a}S_{3[a]}S_{2[a]}S_{1[a]}$) and $Code[b]$ ($S_{4[b]}S_{3[b]}S_{2[b]}S_{1[b]}$). $Group[a]$ means from $O_{1[a]}$ to $O_{4[a]}$, and $Group[b]$ means from $O_{1[b]}$ to $O_{4[b]}$.}\label{fig. 10}
\end{figure}

As shown in Fig. \ref{fig. 4}, the CRO modulates the synchronized frequency according to the input code of $S_{1}$ through $S_{4}$. As mentioned earlier, the frequency tuning range and resolution are determined by choosing a proper $R_{o[\alpha]}$ and the number of sub-ring oscillators. Additionally, the architecture of the CRO can be modified to function as a frequency combiner by employing the two input codes. By extending the sub-ring oscillators as shown in Fig. \ref{fig. 10}, the synchronized frequency is observed at node $Y$ depending on the two input codes of $S_{1[a]}$ to $S_{4[a]}$ and $S_{1[b]}$ to $S_{4[b]}$. $Code[a]$ ($S_{1[a]}$ to $S_{4[a]}$) and $Code[b]$ ($S_{1[b]}$ to $S_{4[b]}$) mean $4$-bit binary codes for $Group[a]$ and $Group[b]$, respectively. Compared to the $4$-bit CRO using one input code as shown in Fig. \ref{fig. 4}, the extended CRO combines two input codes to generate a synchronized frequency. As shown in Fig. \ref{fig. 10}, the extended $4$-bit CRO consists of a bias sub-ring oscillator $O_{0}$, four sub-ring oscillators $O_{1[a]}$ through $O_{4[a]}$ for $Group[a]$, and four sub-ring oscillators $O_{1[b]}$ through $O_{4[b]}$ for $Group[b]$.

The extended $4$-bit CRO is implemented by copying the four sub-ring oscillators controlled by $S_{1[a]}$ to $S_{4[a]}$ into those controlled by $S_{1[b]}$ to $S_{4[b]}$. In Fig. \ref{fig. 10}, assuming that the number of the sub-ring oscillators from $O_{1[a]}$ to $O_{4[a]}$ ($Group[a]$) is $i$ and the number of the sub-ring oscillators from $O_{1[b]}$ to $O_{4[b]}$ ($Group[b]$) is $j$, the average current $I_{avg}$ through each inverter can be generalized by modifying Equation (10) as follows:

\begin{align}
\frac{\left[\begin{array}{c}
G_{0}V_{r[0]}+\left(G_{o_{1[a]}}V_{r_{1[a]}}+{\cdots}+G_{o_{i[a]}}V_{r_{i[a]}}\right)\\
\left(G_{o_{1[b]}}V_{r_{1[b]}}+{\cdots}+G_{o_{j[b]}}V_{r_{j[b]}}\right)
\end{array}\right]}{i+j+1}
\end{align}

{\noindent}where $G_{0}V_{r[0]}$ is the product of the conductance and voltage drop of $R_{0}$ for $O_{0}$ (note that $G_{0}=1/R_{0}$), $G_{o_{1[a]}}V_{r_{1[a]}}$ is the product of the conductance and voltage drop of the resistance (by $R_{0}$, $R_{1}$, and the switch resistance) for $O_{1[a]}$ belonging to $Group[a]$, and $G_{o_{1[b]}}V_{r_{1[b]}}$ is the product of the conductance and voltage drop of the resistance for $O_{1[b]}$ belonging to $Group[b]$, as shown in Fig. \ref{fig. 10}.

\begin{figure}[h!]
\centering\includegraphics[scale = 0.5]{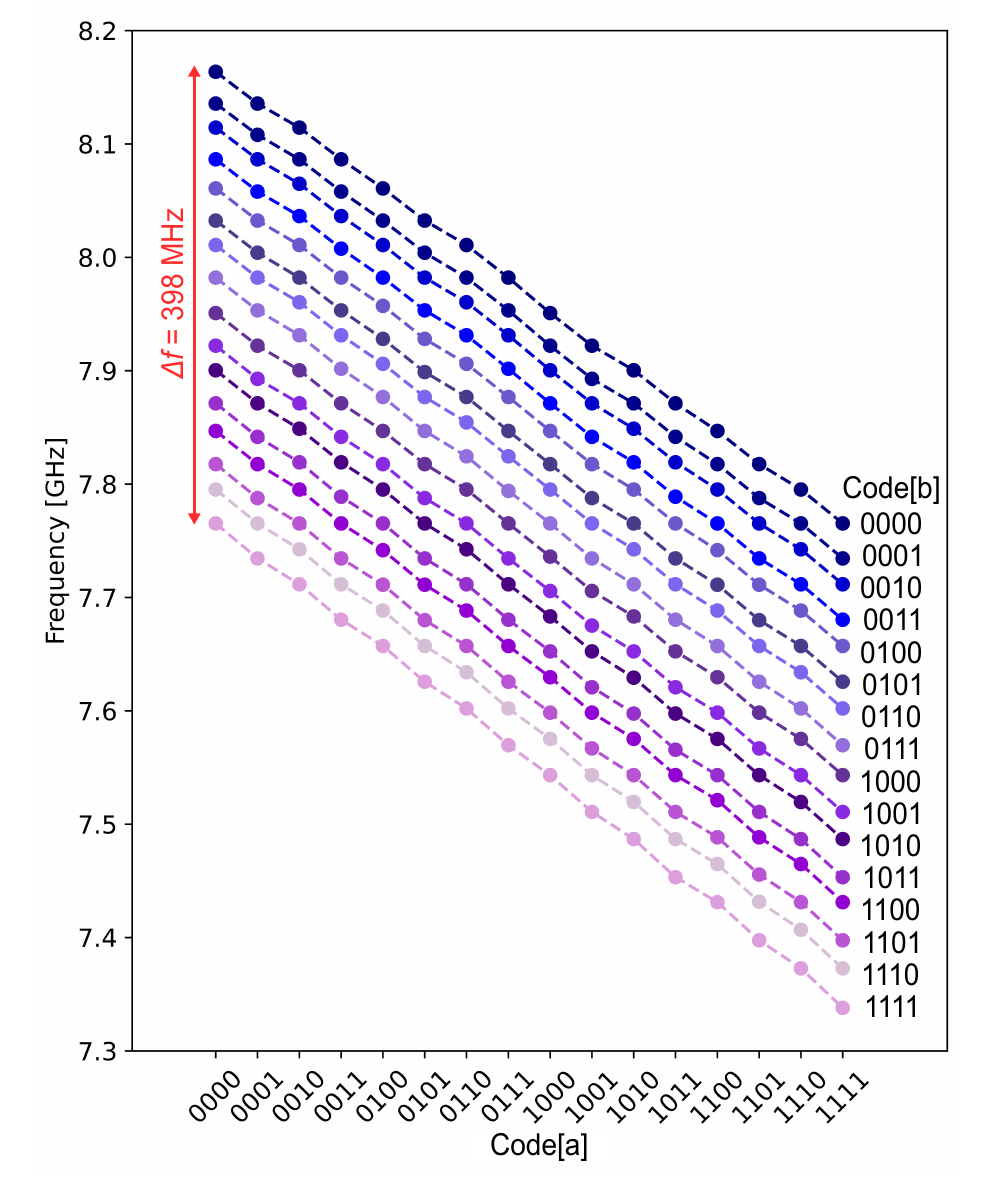}
\caption{{\color{myred}\textbf{Overall frequency profile of the extended $4$-bit CRO.}} Variations of the synchronized frequency at node $Y$ of the extended $4$-bit CRO according to $Code[a]$ (for $Group[a]$) and $Code[b]$ (for $Group[b]$).}\label{fig. 11}
\end{figure}

In Fig. \ref{fig. 10}, $R_{1}$ through $R_{4}$ are equal to $2^{1}{\cdot}R_{u}+R_{\lambda[1]}$ through $2^{4}{\cdot}R_{u}+R_{\lambda[4]}$ expressed in Equations (1) to (4). Note that the same $R_{1}$ is used in $O_{1[a]}$ ($Group[a]$) and $O_{1[b]}$ ($Group[b]$) as shown in Fig. \ref{fig. 10}. Similarly, the resistors, $R_{2}$ to $R_{4}$, used in $O_{2[a]}$ to $O_{4[a]}$ are equally employed in $O_{2[b]}$ to $O_{4[b]}$. $O_{1[a]}$ through $O_{4[a]}$ belong to $Group[a]$ and contribute to the frequency modulation by changing the code, $S_{1[a]}$ through $S_{4[a]}$. $S_{1[a]}$ and $S_{4[a]}$ are the LSB and the MSB, respectively, in $Group[a]$. $O_{1[b]}$ through $O_{4[b]}$ belong to $Group[b]$ and operate by controlling $S_{1[b]}$ through $S_{4[b]}$ in the same way as $Group[a]$. Compared to the $4$-bit CRO shown in Fig. \ref{fig. 4}, the extended $4$-bit CRO is designed using a large number of sub-ring oscillators, resulting in a narrower tuning range and an improved frequency resolution. In the $4$-bit CRO, the frequency tuning range is achieved as $715{\,}\mathrm{MHz}$ (Fig. \ref{fig. 7}). In the extended $4$-bit CRO, the frequency tuning range is achieved as $398{\,}\mathrm{MHz}$ while fixing $Code[a]$ (or $Code[b]$) and varying $Code[b]$ (or $Code[a]$) as shown in Fig. \ref{fig. 11}. Accordingly, as the CRO is extended, the tuning resolution is enhanced while the tuning range narrows, as shown in Figs. \ref{fig. 9} and \ref{fig. 11}.

Fig. \ref{fig. 11} shows the overall frequency variations observed at node $Y$ of the extended $4$-bit CRO shown in Fig. \ref{fig. 10}. In Fig. \ref{fig. 11}, $Code[a]$ and $Code[b]$ mean the $4$-bit codes for $Group[a]$ and $Group[b]$, respectively. In the extended CRO, the bias resistor $R_{0}$ and the unit resistor $R_{u}$ are set to $10{\,}\mathrm{k}\ohm$ and $1{\,}\mathrm{k}\ohm$, respectively. The nonlinear compensation resistors are set identically to those{\textemdash}$R_{\lambda[1]}$ to $R_{\lambda[4]}${\textemdash}of the $4$-bit CRO shown in Fig. \ref{fig. 4}. Therefore, the synchronized frequency of the extended CRO changes linearly depending on $Code[a]$ and $Code[b]$. Since the sub-ring oscillators of $Group[a]$ are identical to those of $Group[b]$, the tuning range{\textemdash}when $Code[a]$ is fixed and $Code[b]$ changes{\textemdash}is almost the same as the tuning range{\textemdash}when $Code[a]$ changes and $Code[b]$ is fixed. For example, if $Code[a]$ is set to $0000$ and $Code[b]$ varies from $0000$ to $1111$, the tuning range is $398{\,}\mathrm{MHz}$, and if $Code[a]$ varies from $0000$ to $1111$ and $Code[b]$ is set to $0000$, the tuning range is almost the same as $378{\,}\mathrm{MHz}$.

In Equation (16), assuming that the extended CRO is driven using two $4$-bit codes, and the product of conductivity and voltage drop is replaced with the symbol $P$, the average current can be rewritten as follows,

\begin{align}
\frac{P_{0}+\sum_{ia=1}^{i}{P_{ia[a]}}+\sum_{ib=1}^{j}{P_{ib[b]}}}{i+j+1}
\end{align}

{\noindent}where $ia$ and $ib$ are the oscillator indexes for $Group[a]$ and $Group[b]$, respectively; $P_{0}=G_{0}V_{r[0]}$; $P_{ia[a]}=G_{o_{ia[a]}}V_{r_{ia[a]}}$ for $Group[a]$; and $P_{ib[b]}=G_{o_{ib[b]}}V_{r_{ib[b]}}$ for $Group[b]$, as expressed in Equation (16). Assuming that the extended CRO is driven using two $4$-bit codes, $i=j=4$ in Equation (17). $P_{1[a]}$ and $P_{4[a]}$ contribute to the LSB and the MSB for $Group[a]$, respectively. $P_{1[b]}$ and $P_{4[b]}$ contribute to the LSB and the MSB for $Group[b]$, respectively. $i$ and $j$ mean the number of sub-ring oscillators for $Group[a]$ and $Group[b]$, respectively. As $i$ and $j$ increase, the frequency tuning range narrows and the tuning resolution becomes finer. When extending the CRO architecture from two groups to four groups, the average current can be expressed as follows,

\begin{align}
\frac{\left(\begin{array}{c}
P_{0}+\sum_{ia=1}^{i}{P_{ia[a]}}+\sum_{ib=1}^{j}{P_{ib[b]}}\\
+\sum_{ic=1}^{l}{P_{ic[c]}}+\sum_{id=1}^{m}{P_{id[d]}}
\end{array}\right)}{i+j+l+m+1}
\end{align}

{\noindent}where $i$, $j$, $l$, and $m$ denote the number of sub-ring oscillators in the four groups from $Group[a]$ to $Group[d]$. $P_{ia[a]}$, $P_{ib[b]}$, $P_{ic[c]}$, and $P_{id[d]}$ represent the general form of the product of conductivity and voltage drop across a resistance from $Group[a]$ to $Group[d]$. The resistance is implemented as a combination of $R_{0}$, an active resistor, and switch resistance (e.g., $(R_{1}||R_{sw})+R_{0}$ and $(R_{2}||R_{sw})+R_{0}$ as shown in Equations (1) and (2)).

As the number of oscillator groups increases, the frequency tuning range becomes narrower, and the resolution becomes finer. Also, the nonlinear resistor $R_{\lambda[\alpha]}$, shown in Equation (5), should be optimized according to the unit resistor $R_{u}$, the switch resistance $R_{sw}$, and the bias resistor $R_{0}$ to maintain linear modulation of the synchronized frequency in the extended CRO.

From an analog computing point of view, the extended CRO can be leveraged as a data accumulator by converting the input code of each oscillator group into a frequency and then averaging (or synchronizing) all the frequencies that represent the oscillator groups. For example, in Equation (18), the $i$-bit input code contributes to the frequency modulation for $Group[a]$. Similarly, the $j$-bit, $l$-bit, and $m$-bit input codes contribute to the frequency modulation for $Group[b]$ through $Group[d]$, respectively. Then, the resulting frequencies are synchronized based on the average current expressed in Equation (18), which implies that the four input data are accumulated and averaged in the frequency domain. In other words, the data change in one of the four oscillator groups is reflected in the synchronized frequency through accumulation and averaging. 
\section{\color{myblue}\Large{C}\large{ONCLUSION}}
In this work, the frequency synchronization and modulation are discussed using a CRO consisting of multiple sub-ring oscillators. The CRO synchronizes all individual frequencies of the sub-ring oscillators, and the synchronized frequency is updated according to a frequency change (by an input code) of each sub-ring oscillator. The CRO is not only employed as a frequency modulator but also leveraged as a data combiner through synchronization by accumulating and averaging data in the frequency domain. As the number of sub-ring oscillators changes, the frequency tuning range and tuning resolution are scaled accordingly. Also, the CRO can be employed as a data combiner to process multiple input data by dividing the sub-ring oscillators into several groups (e.g., $Group[a]$ and $Group[b]$ in Fig. \ref{fig. 10}).

Compared to conventional frequency modulators that exhibit a wide tuning range (e.g., voltage- and current-controlled oscillators), the CRO shows precise tuning in the frequency range and resolution because the modulation is performed by averaging the bias currents of sub-ring oscillators.

From a sensor interface point of view, the CRO can be leveraged as an analog front-end by replacing the resistor (e.g., $R_{1}$ through $R_{n}$ in Fig. \ref{fig. 2}) coupled to each sub-ring oscillator with a physical resistive sensor, generating a frequency change according to the detection of the resistive sensor. Additionally, from an analog computing point of view, the CRO can accumulate and average data in the frequency domain by adjusting the number of sub-ring oscillators per group. Finally, when designing the CRO, the nonlinear properties contributed by transistors have to be compensated so that the CRO exhibits linear frequency modulation. For example, as shown in Equations (1) to (4), $R_{\lambda[1]}$ to $R_{\lambda[4]}$ are appropriately set according to $R_{0}$, active resistors $R_{1}$ through $R_{4}$, and $R_{sw}$.

\section{\color{myblue}\Large{A}\large{CKNOWLEDGMENT}}
The author acknowledges the financial support from the Defense Advanced Research Projects Agency (DARPA) via the NanoWatt Platforms for Sensing, Analysis and Computation (NaPSAC) Program under Grant N660012424004.{\singlespacing} 
\pretocmd{\thebibliography}{\color{mygreen}}{}{}
\balance

\balance
\end{document}